\documentclass[aps,prl,reprint,10pt,longbibliography,nofootinbib,floatfix]{revtex4-2}
\usepackage{amsmath,amssymb,graphicx,booktabs}
\usepackage[colorlinks=true,citecolor=blue,linkcolor=blue,urlcolor=blue]{hyperref}
\hypersetup{pdfauthor={Zhangdong Ye},pdftitle={When Do Two Photons Suffice to Bound Multiphoton Contamination?}}
\newcommand{\Sym}{\mathrm{Sym}}
\newcommand{\Prob}{\mathop{\rm Pr}}

\newcommand{\sub}[1]{\par\medskip\noindent\textbf{#1.}\enspace}
\newcommand{\head}[1]{\section*{#1}}
\begin{document}
\title{When Do Two Photons Suffice to Bound Multiphoton Contamination?}
\author{Zhangdong Ye}
\email{yezhangdong@126.com}
\affiliation{Independent researcher, Ningbo 315100, China}
\date{December 16, 2026}
\begin{abstract}
Can coincidence counts bound the multiphoton fraction of accepted pulses? For passive linear optics with signal-independent background, three probabilities measured with the input blocked determine when two photons give the worst coincidence-to-acceptance ratio for every receiver. If the criterion fails, no universal photon-number cutoff suffices. In a balanced three-output model, changing only background correlations moves the worst case from two to six photons. At high loss the minimizing photon number can diverge, and coherent light approaches the extremum. We derive the smallest universal subtraction that restores the two-photon test and obtain attainable bounds for noncommuting detector responses.
\end{abstract}
\maketitle

A detector clicks in a designated output, and the other outputs remain silent. How often did two or more photons enter the apparatus in such accepted trials? This question occurs in single-photon benchmarking \cite{Kumazawa,Sekatski,Fiurasek} and optical quantum communication \cite{Zhang,Li,Kamin,Biased,Kawa,Kato}. Loss makes it possible for even a bright input to produce just one click. The events discarded as coincidences supply information about those hidden photons.

For a two-port scalar splitter without background, Sekatski \emph{et al.} proved that two photons give the worst ratio of accepted events to coincidences \cite{Sekatski}. Related comparisons enter passive quantum key distribution \cite{Biased,Kawa,Kato}. In a general receiver the minimum \emph{unconditional} coincidence probability grows monotonically with input photon number \cite{Ye}. Postselection changes the question. Both the numerator and the denominator depend on the input, and they may be expectations of noncommuting operators.

Receivers with identical optics and marginal dark-count rates can behave differently. The criterion depends on a combination of joint click probabilities measured with the input blocked. It determines whether a two-photon test is guaranteed to work for every optical network. It also determines the minimum constant that must be subtracted from a raw coincidence probability to restore this guarantee.

\emph{Measurement and target.}---Group the threshold detectors of a passive linear network into $m\ge2$ outputs. Fix the input plane before the modeled loss. One photon has effects $R_j\succeq0$ for optical detection in group $j$ and $O=I-\sum_jR_j\succeq0$ for loss. The one-photon space $\mathfrak h$ can include polarization, spatial and frequency modes. Assume vacuum ancillary inputs. Let $S$ be the set of optically occupied detection groups, and let a random background set $D$, independent of the signal, produce the recorded set $S\cup D$. Correlations within $D$ are allowed.

Call a record confined to the designated group $Z$ and containing a click an acceptance $B$. A coincidence $C$ requires at least two distinct groups. Multiple clicks within $Z$ alone are accepted. Write $B_n,C_n$ for their effects on $\Sym^n\mathfrak h$ and $q_B,q_C$ for their probabilities per gate. For $q_B>0$ the target at threshold $k$ is
\begin{equation}\label{eq:target}
 F_k=\frac{\Prob(B,\ n\ge k)}{q_B}.
\end{equation}
Photon number is a virtual label. Dephasing the input in total photon number preserves all click statistics.

For a fixed offset $\lambda$ satisfying $C_n\succeq\lambda I$ in all sectors, define the best sector constant
\begin{equation}\label{eq:c}
 c_n(\lambda)=\sup\{c\ge0:C_n-\lambda I\succeq c B_n\}.
\end{equation}
For positive definite $B_n$ in finite dimension this is the lowest generalized eigenvalue. The inequality also covers singular effects. If $c_n(\lambda)\ge c_k(\lambda)>0$ for $n\ge k$, then for finite $c_k(\lambda)$,
\begin{equation}\label{eq:bound}
 F_k\le\min\left\{1,\frac{q_C-\lambda}{c_k(\lambda)q_B}\right\}.
\end{equation}
The issue is when one sector suffices to justify this step. For example, without background $k=2$ uses the symmetric restrictions of
\begin{align}
 C_2&=\sum_{i\ne j}R_i\otimes R_j,\nonumber\\
 B_2&=(O+R_Z)^{\otimes2}-O^{\otimes2},
\end{align}
where $i,j$ run over detected groups. For two scalar outputs of response $z,x>0$ and loss $\ell=1-z-x$, these give $1/c_2(0)=(z+2\ell)/(2x)$, recovering the result of Ref.~\cite{Sekatski}. For a two-dimensional polarization input the same calculation is a $3\times3$ matrix problem regardless of the number of detectors.

\emph{A test on vacuum records.}---With the input blocked, measure
\begin{equation}
 a=\Prob(D=\varnothing),\quad u=\Prob(D=\{Z\}),\quad
 v=\Prob(|D|\ge2).
\end{equation}
Set $\gamma=a+u$ and assume $a>0$. Then $v\le1-\gamma$. Adding optical clicks cannot destroy a coincidence, so $C_n\succeq vI$. Write $[x]_+=\max(x,0)$.

\emph{Theorem.} For a fixed background law, any fixed integer $k\ge1$, and $0\le\lambda\le v$, the implication
\begin{equation}\label{eq:imp}
 C_k-\lambda I\succeq cB_k\ \Longrightarrow\
 C_n-\lambda I\succeq cB_n\quad(n\ge k)
\end{equation}
holds for all passive receivers and all $c\ge0$ if and only if
\begin{equation}\label{eq:threshold}
 \boxed{\displaystyle\lambda\ge\lambda_*=
 \frac{[\gamma v-(1-\gamma)u]_+}{a}.}
\end{equation}
Below threshold, for every proposed finite cutoff, some receiver has its minimum strictly beyond it.

In particular, subtracting the full vacuum coincidence probability $v$ always works. Vacuum subtraction is familiar for unconditional subspace weights \cite{Li}. Here the smallest sufficient shift for a \emph{conditional} ratio can be smaller. If the dark flag at $Z$ is independent of the other flags jointly, $\lambda_*$ is precisely the probability that two or more groups outside $Z$ fire on vacuum. Thus two independent groups require no shift. With three groups, two outside dark clicks can signal a coincidence without any click at the accepted port. To see the role of correlations, suppose the $Z$ dark probability is zero and the outside groups each have dark probability $d<1/2$. If the two flags are mutually exclusive, $\lambda_*=0$. If independent, $\lambda_*=d^2$. If they always fire together, $\lambda_*=d$. Marginal calibration alone cannot distinguish these cases.

The criterion is uniform over optics. A particular receiver may need a smaller offset. For example, at $p=10^{-3}$ per output in the balanced model below, changing two outside flags of marginal probability $10^{-4}$ from independent to perfectly correlated moves the minimum from two to six photons (Sec.~S2).

\emph{Proof.}---For a fixed optical set $S$, average the score $\mathbf{1}_C-\lambda-c\mathbf{1}_B$ over the background and denote it by $w_c(S)$. Two values matter,
\begin{align}
 w_c(\varnothing)&=v-\lambda-cu,\nonumber\\
 w_c(\{Z\})&=1-\gamma-\lambda-c\gamma .
\end{align}
On every set containing an outside group the score is nonnegative and nondecreasing under adding groups. In the range \eqref{eq:threshold}, whenever $w_c(\{Z\})\le0$ one also has $w_c(\varnothing)\le0$. If $w_c(\{Z\})>0$, the score is either nonnegative everywhere or nondecreasing on all sets. In the latter case the empty score is negative, and adding an outside group to $\{Z\}$ gives a certain coincidence. These cases propagate positivity by adding one photon at a time.

To justify this reasoning for arbitrary bosonic inputs, put $R_0=O$. On the labeled tensor space let
\begin{equation}\label{eq:word}
 \widetilde W_n=\sum_{\mathbf j} w_c(S_{\mathbf j})
 R_{j_1}\otimes\cdots\otimes R_{j_n},
\end{equation}
where $S_{\mathbf j}$ contains the distinct nonzero labels. Its symmetric restriction is $W_n=C_n-\lambda I-cB_n$. Indeed the optical silence effect on any set $L$ is $(I-\sum_{j\in L}R_j)^{\otimes n}$ on symmetric states \cite{Ye}. Inclusion and exclusion give Eq.~\eqref{eq:word}. No factorization of the input state enters. For a nondecreasing score, $\widetilde W_{n+1}\succeq\widetilde W_n\otimes I$ follows term by term. A related closure property is used in Ref.~\cite{Wang}.

It remains to treat two nonpositive scores, for silence and $Z$ alone. Put $Y=O+R_Z$. For $n\ge k$ we claim
\begin{equation}\label{eq:lift}
 \widetilde W_n\succeq
 \frac{\displaystyle\sum_{|J|=k}
    \widetilde W_k^{(J)}\otimes Y^{\otimes J^c}}
 {\binom{n-1}{k-1}} .
\end{equation}
Superscripts place factors at the indicated positions. In a word containing an outside detection, only subsets $J$ containing \emph{all} outside positions contribute. At most $\binom{n-1}{k-1}$ subsets do, and their scores lie between zero and the full score. In a word with only losses and at least one $Z$, at least that many subsets contain a fixed $Z$ position. Each gives the full nonpositive score, and all other contributions are nonpositive. For pure loss all $\binom nk$ subsets give the same nonpositive score. This proves Eq.~\eqref{eq:lift}. Every symmetric $n$-photon vector is symmetric on $J$, so $W_k\succeq0$ suffices for positivity after compression.

For necessity put $t=(1-\gamma-\lambda)/\gamma$ and $\Delta=v-\lambda-tu$. Below threshold $\Delta>0$. In a single mode let the probability of optical detection be $z\in(0,1)$ at $Z$ and initially zero elsewhere. Then
\begin{equation}\label{eq:escape}
 c_n(\lambda)=t+\frac{\Delta(1-z)^n}{\gamma-a(1-z)^n}
\end{equation}
decreases strictly to $t$ for $n\ge1$. Give all outside groups positive responses totaling $\epsilon$, taken from the loss. By continuity, any prescribed finite list of ratios is still beaten by a later one for small enough $\epsilon$. At fixed $\epsilon>0$, $B_n$ tends to zero and $C_n$ to one, so a finite minimum exists. This proves necessity and the cutoff claim. \hfill$\square$

\begin{figure}[t]
\includegraphics[width=\columnwidth]{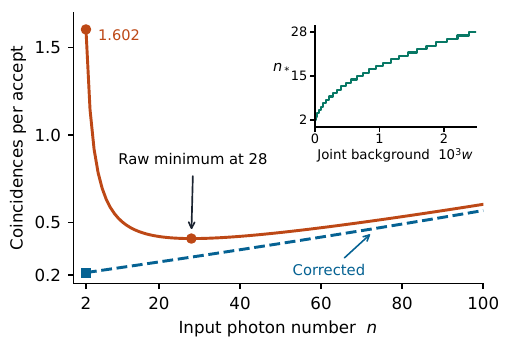}
\caption{Balanced outputs with $p=10^{-3}$ and outside dark marginals $d=0.05$. The solid curve gives $c_n(0)$ for independent flags. The dashed curve gives $c_n(d^2)$. The inset varies the joint dark probability $w$ at fixed marginals. Markers show the raw two-photon value and the two minima over $n\ge2$. The plots use the exact model and AI-assisted plotting code.}
\label{fig:sectors}
\end{figure}

The mechanism is visible in Eq.~\eqref{eq:escape}. At zero outside response, increasing the input suppresses the weight of an optically silent gate, which carries the excess $\Delta$. At small positive outside response this competes with an increasing probability of a real outside hit. With $z$ fixed the minimizing photon number grows as $\log(1/\epsilon)/[-\log(1-z)]+O(1)$ (Supplemental Material \cite{SM}). Varying all responses together leads to a different scaling.

\emph{Equal optical efficiencies.}---Even a balanced receiver can exhibit arbitrarily large minimizing photon numbers. Let each of three groups detect a photon with probability $0<p<1/3$, with loss otherwise. Only the two outside groups have background, with equal marginals $d$ and joint probability $w$. Now $\gamma=1-2d+w$, $v=\lambda_*=w$. Put $s=1-3p$, $b=1-2p$. Direct counting gives
\begin{equation}\label{eq:toy}
 B_n=\gamma(b^n-s^n),\qquad C_n=1-(1-w)b^n-2B_n .
\end{equation}
The sign of $c_{n+1}(0)-c_n(0)$ is the sign of
\begin{equation}\label{eq:stairs}
 D_n=2s^{-n}-3b^{-n}+1-w ,
\end{equation}
since $C_{n+1}B_n-C_nB_{n+1}=p\gamma(sb)^nD_n$. The sequence $D_n$ increases strictly. The first $n\ge2$ with $D_n\ge0$ minimizes the raw ratio, with a tie at $n+1$ for equality (Fig.~\ref{fig:sectors}).

At fixed $d,w$ with $w>0$, let $y>1$ solve $2y^3-3y^2+1=w$. Sending $p$ to zero with $np$ fixed in Eq.~\eqref{eq:stairs} and using strict increase gives
\begin{equation}\label{eq:bal}
 p n_*\longrightarrow\log y,\qquad
 c_2(0)\sim\frac{w}{2\gamma p}.
\end{equation}
A classical probe approaches the actual worst case. A coherent pulse of mean photon number $\mu$ replaces $b^n,s^n$ by $e^{-2p\mu},e^{-3p\mu}$ in Eq.~\eqref{eq:toy}. Taking $\mu=(\log y)/p$ gives the same limiting ratio as $n_*$, while the accepted single-photon probability $\gamma p\mu e^{-\mu}$ vanishes. Thus an invalid two-photon upper bound can tend to zero while the true multiphoton fraction tends to one.

\begin{figure}[t]
\includegraphics[width=\columnwidth]{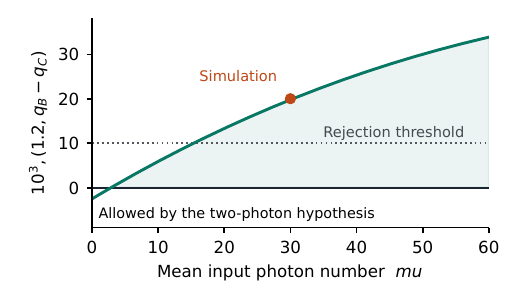}
\caption{An observable test using independent background flags. The line is the coherent-state prediction and the point is one simulation of $500\,000$ gates. Extending the uncorrected two-photon bound would require a nonpositive population score. The dotted line is a finite-sample decision threshold. The plot uses AI-assisted simulation and plotting code.}
\label{fig:test}
\end{figure}

\emph{A test using clicks alone.}---For $p=10^{-3}$ and independent software-injected flags with $d=0.05$, the minimizing sector is 28. The raw ratio falls from $1.60236$ at two photons to $0.40810$. At $\mu=30$ the predicted rates are $q_B=0.0251196$ and $q_C=0.0103507$. Substituting the two-photon value into Eq.~\eqref{eq:bound} without correction would give $F_2\le0.2572$. Yet vacuum cannot be accepted here and $B_1=\gamma p$, so the very same rates imply $F_2\ge1-\gamma p/q_B\simeq0.9641$. This contradiction needs no assumption about the source once the rates and receiver are known.

For a test tolerant of calibration errors, assume $R_Z\preceq0.0011 I$ and a $Z$ dark probability of at most $10^{-4}$. Independent $5\%$ outside flags added by logical OR give $C_n\succeq0.05^2 I$ and $B_n\preceq0.95^2(2\times0.0011+10^{-4})I$ for $n\le2$. Thus a valid raw extrapolation would imply $1.2q_B-q_C\le0$ for every source. Figure~\ref{fig:test} shows a simulation with sample score $0.0200244$. For $500\,000$ independent gates and a fixed threshold of $0.010$, Hoeffding's inequality \cite{Hoeffding} bounds the false-rejection probability by $1.07\times10^{-9}$ conditional on the calibration.

\emph{What can two rates certify?}---The offset restores the ratio test. One can also exploit coincidences that must occur on single-photon inputs. Choose $\sigma\ge0$ such that $G_1\succeq0$, where
\begin{equation}\label{eq:G}
 G_n=C_n-vI-\sigma(B_n-uI).
\end{equation}
If $G_2\succeq rB_2$ for $r>0$, then
\begin{equation}\label{eq:tight}
 \Prob(B,\ n\ge2)\le
 \frac{q_C-v-\sigma(q_B-u)}{r}.
\end{equation}
Indeed, $G_0=0$. The score of $G_n-rB_n$ on optical silence is $-ru\le0$ and on outside detections it is nonnegative and nondecreasing under inclusion. The same two cases used in Eq.~\eqref{eq:lift} propagate the bound.

For a concrete noncommuting example take an equal splitter into the three Pauli bases. The six detector efficiencies, in opposite pairs along $Z,X,Y$, are $(0.090,0.075,0.100,0.060,0.085,0.070)$. Each group has independent background probability $0.005$ per gate. A uniform mixture of the six polarizations, each with Poisson mean $0.2$, generates $q_C=0.000315594$ and $q_B=0.0102450$. Using just these two rates and the calibrated receiver, the upper limit on $F_2$ falls from $26.83\%$ with $\lambda=v$ to $15.49\%$ with Eq.~\eqref{eq:tight}. A mixture of vacuum, one photon and two photons with respective weights $0.83469$, $0.13706$ and $0.02825$ (rounded) reproduces both rates and attains the latter value. Thus the gap to the generating fraction of $9.65\%$ cannot be closed without additional information. Details and finite-count bounds appear in the Supplemental Material \cite{SM}.

The background test can be performed using ordinary threshold records. In a laboratory test the outside dark flags can be switched between independent and mutually exclusive replays of the same optical record. This holds the single-group marginal probabilities fixed while changing the vacuum coincidence rate. A coherent pulse suffices to reveal the failure of the raw comparison. With a calibrated offset, small matrices can instead certify a bound and supply states attaining it. The bounds refer to a specified optical plane. Their use for secret-key inference requires a separate protocol analysis.

\paragraph*{Data availability.}
The arXiv ancillary files include the numerical tables, simulated click counts, Python scripts and figure code. No experimental data were used.

\paragraph*{AI Use Disclosure.}
At the author's direction, OpenAI ChatGPT (GPT-6) assisted with mathematical reasoning, literature comparison, manuscript drafting, simulation, and figure code. Checks included direct counting, rational arithmetic, independent matrix constructions, and explicit states attaining the bounds. The computational methods are detailed in the Supplemental Material.

\onecolumngrid
\clearpage
\hypertarget{supplement}{}\section*{Supplemental Material}
\setcounter{equation}{0}
\setcounter{table}{0}
\renewcommand{\theequation}{S\arabic{equation}}
\renewcommand{\thetable}{S\arabic{table}}
\renewcommand{\theHequation}{S\arabic{equation}}
\renewcommand{\theHtable}{S\arabic{table}}
\head{S1. Optical effects and the calibration threshold}
\noindent Reference numbers in square brackets refer to the Letter. A passive isometry with ancillary vacuum and disjoint output groups gives a one-photon POVM $(O,R_1,\ldots,R_m)$. For instance, if $V$ is the isometry and $P_j$ projects on the detected outputs of group $j$ after dilating all losses, $R_j=V^\dagger P_j V$. These effects can fail to commute. The passive linear optical network acts on $n$ photons by the symmetric restriction of $V^{\otimes n}$. Pulling back a sum of output occupation projectors thus gives the labeled sum in the Letter, restricted to symmetric inputs. Equivalently, one may use the silence operators of~\cite{Ye}.

\sub{Direct calculation}Write $\gamma_j=\Prob(D\subseteq\{j\})$, $A_j=O+R_j$, $\gamma_Z=\gamma$, and $a=\Prob(D=\varnothing)>0$. Omitting symmetric restrictions in formulas, the exact effects are
\begin{align}
 E_n&=a O^{\otimes n},&
 B_n&=\gamma A_Z^{\otimes n}-E_n,\nonumber\\
 C_n&=I-\sum_j\gamma_j A_j^{\otimes n}+(m-1)E_n .\label{eq:closed}
\end{align}
Here $E$ denotes a silent record. The last expression corrects for counting silence in every group. At $n=0$ tensor powers equal one, giving $B_0=u$ and $C_0=v$. For two scalar outputs with no background, $B_n=(z+\ell)^n-\ell^n$ and $C_n=1-(z+\ell)^n-(x+\ell)^n+\ell^n$. The two-photon extremum for these probabilities is already in Appendix D of~\cite{Sekatski}. Comparisons of multiphoton contributions and discarded outcomes also appear in~\cite{Biased,Kawa,Kato}, for protocol-specific definitions of the tagged events.

\sub{Which background events require a correction?}
Let $t=(1-\gamma-\lambda)/\gamma$. For $c\ge t$, the scores at silence and at $Z$ alone are both nonpositive precisely when $v-\lambda-cu\le0$. At $c=t$ this is $\gamma v-(1-\gamma)u\le a\lambda$. Also $a v-\gamma v+(1-\gamma)u=u(1-\gamma-v)\ge0$, so $\lambda_*\le v$. For $c<t$ and a negative empty score, all inclusions increase or preserve the score. In particular adding an outside label to $Z$ alone raises it to $1-\lambda$. This proves the case distinction used in the Letter.

If the $Z$ dark flag has probability $d_Z$ and is independent of the outside set, let $w$ be the probability of at least two outside dark flags. Then $a=(1-d_Z)\gamma$, $u=d_Z\gamma$ and $v=d_Z(1-\gamma)+(1-d_Z)w$. Substitution gives $\lambda_*=w$. Merging all outside groups into one keeps the same $B$ and changes $C$ to coincidences involving $Z$. It restores a zero-offset test under this independence assumption. It is a different statistic and its constant must be recomputed.

\clearpage
\head{S2. Two ways the minimizing sector can diverge}

\sub{Asymmetric loss}Choose fixed $0<z<1$, outside optical probability $\epsilon>0$, and loss $S=1-z-\epsilon>0$. Put $T=1-\epsilon$, $A=-\log(1-z)$, and let $\lambda<\lambda_*$ be nonnegative. Set $\Delta=v-\lambda-tu>0$. Partition the optical words according to whether there is an outside hit, only $Z$, or pure loss. The middle class has score zero at $c=t$. Thus
\begin{align}
 B_n&=\gamma T^n-aS^n,\nonumber\\
 B_n[c_n(\lambda)-t]&=\Delta S^n+H_n,\\
 (1-\lambda)n\epsilon(T^{n-1}-S^{n-1})&\le H_n\le(1-\lambda)(1-T^n).
\end{align}
Here $H_n$ is the contribution of words with an outside hit. For the lower bound retain exactly one outside hit and at least one optical $Z$ hit. These words earn $1-\lambda$ irrespective of the background. Because $S/T\le1-z$ and $n(1-z)^{n-1}\le1/z$, this implies
\begin{equation}
 \gamma[c_n(\lambda)-t]\ge \Delta(S/T)^n+
 (1-\lambda)(n-1/z)\epsilon/T.\label{eq:low}
\end{equation}
Take $N=\lceil\log(1/\epsilon)/A\rceil$. At $n=N$ we have $S^N\le\epsilon$ and $T^N\ge1-N\epsilon$, hence
\begin{equation}
 \gamma[c_N(\lambda)-t]\le (1-\lambda)N\epsilon+O(\epsilon).
\end{equation}
The constants in the remainder can depend on the fixed $z$ and background law. For fixed $k$ and small $\epsilon$, the minimizer over $n\ge k$ exists by Eq.~\eqref{eq:low} and satisfies $n_*\le N+O(1)$. If $n_*=N-j$ with $j\ge0$, then $(S/T)^{N-j}\ge c_0\epsilon e^{Aj}$ for some $c_0>0$ independent of $\epsilon,j$. Indeed $[S/(1-z)]^N\to1$ and $(1-z)^N\ge(1-z)\epsilon$. Comparing the two inequalities forces $c_0\Delta e^{Aj}\le(1-\lambda)j+O(1)$, so $j$ is bounded. We obtain
\begin{equation}
 n_*=\frac{\log(1/\epsilon)}{A}+O(1),\qquad
 c_{n_*}(\lambda)=t+\frac{(1-\lambda)\epsilon\log(1/\epsilon)}{\gamma A}+O(\epsilon).
\end{equation}

\sub{Balanced loss}For the balanced model of the Letter, the outside groups are symmetric. The probability that the record is confined to either specified outside group, including silence, is $(1-d)b^n$. Subtracting the union of the three confinement events gives the stated $C_n$. The forward difference of the sign function is $D_{n+1}-D_n=6p(s^{-n-1}-b^{-n-1})>0$. For any fixed $m\ge2$ the boundary between $m$ and $m+1$ occurs at $w_m=2s^{-m}-3b^{-m}+1=3m(m+1)p^2+O(p^3)$ when it lies in the allowed interval for $w$. Subtracting $wI$ changes the numerator to $(1-w)(1-b^n)-2B_n$, with a strictly increasing corrected ratio.

For $p\mu=\log y$ the coherent-state ratio is
\begin{equation}
 \frac{q_C}{q_B}=\frac{y^3-(1-w)y}{\gamma(y-1)}-2 .
\end{equation}
Its derivative has the sign of $2y^3-3y^2+1-w$. For $w>0$ the minimum is $(3y^2-1+w)/\gamma-2$ at the root $y>1$. This equals the limiting sector minimum, since $b^{n_*}\to y^{-2}$ and $s^{n_*}\to y^{-3}$. At $d=0.05$ and $w=d^2$ we obtain $\log y=0.028195$ and a limiting minimum of $0.411668$.

\sub{Low background at fixed marginals}Take $p=10^{-3}$ and $d=10^{-4}$. The boundary $w_2\simeq1.81206\times10^{-5}$ lies between $d^2$ and $d$. Independent flags therefore give $n_*=2$. If both outside flags always fire together, $w=d$ and $w_5<w<w_6$, so $n_*=6$. Here $c_2(0)\simeq0.053138$ and $c_6(0)\simeq0.031966$. A coherent probe with $\mu=6$ gives $q_B\simeq0.00591009$ and $q_C\simeq0.000206915$. The raw extrapolation would give $F_2\le0.6589$, whereas $B_0=0$ and $B_1=\gamma p$ imply $F_2\ge1-\gamma p/q_B\simeq0.8308$. This is a population calculation for a common background event, with no assumption that such correlations are typical of a detector.

\clearpage
\head{S3. An attainable bound with noncommuting responses}

\sub{Attainment from two rates}Use the notation $G_n=C_n-vI-\sigma(B_n-uI)$ of the Letter. Choose a feasible $\sigma\ge0$ with $G_1\succeq0$ and a positive $r$ with $G_2\succeq r B_2$. Set $\tau=[q_C-v-\sigma(q_B-u)]/r$. For unit vectors $\psi_1,\psi_2$ in the respective kernels of $G_1$ and $G_2-rB_2$, write $b_i=\langle\psi_i|B_i|\psi_i\rangle$. If $b_1>u$ and $b_2>0$, define
\begin{equation}\label{eq:mix}
 P_2=\frac{\tau}{b_2},\qquad P_1=\frac{q_B-u-P_2(b_2-u)}{b_1-u},\qquad P_0=1-P_1-P_2 .
\end{equation}
Whenever all three weights are nonnegative, mix vacuum and the two pure states with those weights. The $B$ rate is $q_B$ by construction. The kernel conditions give $q_C=v+\sigma(q_B-u)+rP_2 b_2$. Thus the mixture attains $\tau$, proving optimality among arbitrary inputs consistent with the two rates. This construction does not assert tightness for all rate pairs. It can cease to be feasible under additional source constraints. In particular, the optimizing states need not share the photon statistics used to generate the example.

\sub{Polarization example}For $j=Z,X,Y$ with Pauli operators $\sigma_j$, take
\begin{equation}
 R_j=\big[(\eta_{j+}+\eta_{j-})I+(\eta_{j+}-\eta_{j-})\sigma_j\big]/6.
\end{equation}
The six efficiencies are $(0.9,0.75,1,0.6,0.85,0.7)$ times a scale factor $l$, following Fig.~2(b) of~\cite{Ye}. The factor $1/6$ combines the equal three-way split with Pauli projectors. Each group has a dark flag of probability $d$ independent of both other groups. In particular, $u=d(1-d)^2$, $v=3d^2-2d^3$, and $\lambda_*=d^2$.

For each of the six equiprobable input polarizations $e$, put $h_j=(1-d)\exp[-0.2\langle e|R_j|e\rangle]$. Poisson splitting gives $q_B(e)=(1-h_Z)h_Xh_Y$ and $q_C(e)=1-\sum_{i<j} h_i h_j+2h_Zh_Xh_Y$. Average these rates before dividing. The generating fraction removes the vacuum and single-photon accepts from $q_B$. We calculate $\sigma$ as the largest feasible slope on one photon and $r$ as the least generalized eigenvalue on two photons. The table compares the resulting fraction with the bound using $\sigma=0$ (offset $v$). All entries refer to exact population probabilities evaluated numerically.

\begin{center}
\small
\begin{tabular}{@{}ccrrrrr@{}}
\toprule
$l$ & $d$ & $q_B$ & $q_C$ & Offset only & Attainable & Generating\\
\midrule
1 &0 & 0.04817881 &0.00780584 &10.36\%&10.36\%&6.54\%\\
0.1 &0 &0.00542757 &0.00008455 &22.97\%&22.97\%&17.03\%\\
1 &0.005 &0.05191661&0.00926622&11.05\%&9.71\%&6.01\%\\
0.1&0.005&0.01024499&0.00031559&26.83\%&15.49\%&9.65\%\\
\bottomrule
\end{tabular}
\end{center}
For the last row, $\sigma=0.026461567$, $r=0.063480397$, $b_1=0.033023323$ and $b_2=0.056177396$. Equation~\eqref{eq:mix} yields $(0.83468817,0.13706488,0.02824695)$. The supplied data include the complex vectors. For $d=0$ the single-photon score vanishes with $\sigma=0$ and one can use a top eigenvector of $R_Z$.

\small\sub{Independent interval check}For the last row we also work over the Gaussian rationals in the basis $|00\rangle,|01\rangle+|10\rangle,|11\rangle$ with Gram matrix $\mathrm{diag}(1,2,1)$. Leading principal minors certify positive definiteness at a lower slope and a negative principal minor excludes the upper slope. Both $B_i-uI$ are positive definite, so endpoint tests also bracket $r$. The resulting intervals are
\[0.02646156694<\sigma<0.02646156695,\qquad 0.06348039745<r<0.06348039750 .\]
We enclose each exponential between alternating Taylor sums of degrees 23 and 22. Summing nonnegative mask probabilities gives $0.15488937<\tau/q_B<0.15488939$. From $B_1\succ0.025I$, $B_2\succ0.04I$ and $0<\tau<q_B-u$ we obtain $P_2<0.040$, $0<P_1<0.265$ and $P_0>0$. This check uses no floating-point eigensolver.

\clearpage
\normalsize\head{S4. A falsifiable test with threshold detectors}

\sub{Apparatus and controls}Define the input plane ahead of a calibrated common attenuator and equal three-way splitter. Use a clocked coherent source, three groups of threshold detectors, and a record for every gate including empty gates. The nominal total registration probability is $3p=0.003$. In the two outside groups add independent Bernoulli flags of probability $d=0.05$ by logical OR in software. This deliberately large setting is a controlled background challenge. It is not an estimate of the intrinsic dark probability of the detectors.

Measure the baseline with blocked input, characterize response over all admitted modes and check recovery between gates. The nominal model assumes negligible intrinsic background. For a control use the same optical records with mutually exclusive added flags of the same marginal probability. The control has $w=0$ and its own two-photon ratio, $0.225564$, in the ideal model. Its population score $c_2(0)q_B-q_C$ is $-0.0024851$ at $\mu=30$, compared with $+0.0299000$ in the independent challenge. This comparison keeps all single-group marginals fixed. The two replays are paired, not independent data sets.

\sub{Decision rule for the independent challenge}Test the implication that a comparison established at two photons holds in every sector $n\ge2$. Assume $R_Z\preceq0.0011 I$, a $Z$ background probability at most $10^{-4}$, and two software flags independent of all physical records and of each other. The union bound for at most two optical opportunities and one background opportunity gives
\begin{equation}
 C_n\succeq 0.05^2I,\quad B_n\preceq (1-0.05)^2(2\times0.0011+10^{-4})I,\quad n=0,1,2.
\end{equation}
The guaranteed ratio is at least $1.20438$. A valid extension would force the mean of $X=1.2\mathbf{1}_B-\mathbf{1}_C$ to be nonpositive for every input, including vacuum and one photon. This conclusion does not require knowledge of $\mu$. Fix $N=500\,000$ independent gates and reject at $\bar X\ge0.010$. Under the proposed extension, the bounded range $[-1,1.2]$ gives~\cite{Hoeffding}
\begin{equation}
 \Prob(\bar X\ge0.010)\le \exp[-2N(0.010)^2/2.2^2]<1.07\times10^{-9}.
\end{equation}
At the nominal independent alternative $\mathbb E X=0.019792832$, the corresponding upper bound on missed detection is $2.49\times10^{-9}$. The latter uses the coherent-state model. These are prospective design bounds conditional on calibration, with no allowance for estimating the calibration itself. If its joint failure probability is $\epsilon_{\rm cal}$, add that budget. A device with memory requires a justified conditional model or a different concentration bound.

\sub{Simulation}A coherent pulse gives independent optical clicks of probability $1-\exp(-p\mu)$ in each group. The calculation uses seed 260704186 and one uniform random number per gate to select the joint mask, after all optical samples have been drawn. The simulated independent records give $K_B=12696$, $K_C=5223$, hence $\bar X=0.0200244$. The paired exclusive control gives $12660$ and $4110$. The threshold $0.010$ above applies only to the independent challenge. The population contradiction in the Letter uses model probabilities. Replacing probabilities by observed frequencies in that contradiction without confidence limits would not give a finite-data guarantee.

\clearpage
\head{S5. From expectation inequalities to event counts}

\noindent Let $T$ be the virtual outcome $B$ restricted to $n\ge2$. The remaining effects are $B-T$, $C$ and $I-B-C$. This is a valid refinement because the measurement is block diagonal in photon number. Write $K_B,K_C,J$ for the counts of $B,C,T$ through gate $N$. The last count is generally hidden.

\sub{A simultaneous bound}Assume the full-space comparison
\begin{equation}
 C\succeq \beta I+\sigma B+rT,\qquad \sigma\ge0,\quad r>0 .
\end{equation}
The offset-only inequality has $\beta=\lambda$ and $\sigma=0$. The stronger inequality uses $\beta=v-\sigma u$. For a fixed $t>0$ put $x=1-e^{-t}$, $A=1+\sigma x$, $H=1+rx/A$, and $V=1-\beta x>0$. The one-gate effect for the multiplicative score is
\begin{align}
 &I-B-C+A(B-T)+AH T+e^{-t}C\nonumber\\
 &\hspace{20mm}=I-x(C-\sigma B-rT)\preceq V I.
\end{align}
Thus $M_N=e^{-tK_C} A^{K_B}H^J/V^N$ is a nonnegative supermartingale starting at one whenever the one-gate comparison holds conditionally on the preceding refined record. This includes arbitrary entanglement across a sequence of inputs measured by fixed local product measurements. Conditioning on earlier outcomes leaves a valid state at the next site. The score construction uses the same fixed calibration for every gate.

By the maximal inequality for nonnegative supermartingales~\cite{Howard}, except with probability at most $\alpha$, simultaneously over all $N$,
\begin{equation}
 J\le \frac{tK_C+N\log V-K_B\log A+\log(1/\alpha)}{\log H}.
\end{equation}
One may cap the count at $K_B$ and take the integer floor. For $K_B>0$ the count fraction is bounded by division. Choose $t$ in advance, or assign a failure budget to each member of a fixed grid before optimizing. Calibration uncertainty must be covered jointly. This count statement does not estimate a secret key or lift a protocol security proof.

\sub{Computational methods and reproducibility}The ancillary programs use independent constructions of the effects. One appends a photon to normalized symmetric occupation states and takes the union of labels. The other evaluates the silence powers by substitution of homogeneous polynomials, checking all entries. For 32 fixed-seed noncommuting qubit receivers, eight background laws and sectors through eight photons, the maximum entrywise discrepancy in 2304 tests was $1.56\times10^{-15}$ after rounding. There were 12096 offset and 3024 slope comparisons, including repeated boundary cases. The smallest numerical slack was $-7.10\times10^{-15}$ to the displayed precision. These are floating-point diagnostics. The balanced example uses exact rational arithmetic to locate the change of sign between 27 and 28, followed by the analytic monotonicity of $D_n$.

OpenAI ChatGPT (GPT-6) assisted in deriving the comparisons, designing the numerical checks, writing and debugging the Python programs, and generating the figures from computed values. The supplied code, mask counts, tables and parameters permit independent reproduction. All records are simulated.

\end{document}